**Title**

# Ultra-high-capacity and Stable Cathodes for Sodium-ion Batteries Discovered by Lifecycle-aware Active Learning

**Authors**

Xuyu Dong[1,2,5†], Biao Ran[1,2†], Ye Wei[3], Yi Zhong[4], Mingwei Li[1], Chao Yang[1,2*], Da Shu[1,2*], Jiao Zhang[1,2], Zheng Liu[5*], Chaopeng Fu[1,2*]

**Affiliations**

[1] School of Materials Science and Engineering, Shanghai Jiao Tong University, Shanghai, 200240, China.

[2] Inner Mongolia Research Institute, Shanghai Jiao Tong University, Hohhot 010010, China.

[3] Department of Data Science/ Materials Science, City University of Hong Kong, Hong Kong, 999077, China.

[4] Faculty of Materials Science and Energy Engineering/Institute of Technology for Carbon Neutrality, Shenzhen Institute of Advanced Technology, Chinese Academy of Sciences, Shenzhen 518055, China.

[5] School of Materials Science and Engineering, Nanyang Technological University, Singapore 639798, Singapore.

† **Xuyu Dong** and † **Biao Ran** contributed equally to this work.

* Corresponding authors: Dr. Chao Yang, Email: yangchao1987@sjtu.edu.cn; Prof. Da Shu, Email: dshu@sjtu.edu.cn; Prof. Zheng Liu, Email: z.liu@ntu.edu.sg; Prof. Chaopeng Fu, Email: chaopengfu@sjtu.edu.cn.

## Abstract

Sodium-ion batteries are widely regarded as one of the most promising next-generation energy-storage technologies, yet overcoming the long-standing trade-off between capacity and cycling stability remains a central challenge in multicomponent cathode design. Trial-and-error discovery is slow in this high-dimensional space, while composition-only screening and predictions based on static DFT-relaxed structures overlook the effects of synthesis conditions and cycling protocols. A lifecycle-aware active-learning framework encodes composition, processing, and cycling protocol (CPP) descriptors to predict capacity and retention. The CPP-based model improves predictive accuracy and generalizes to unseen samples. Each closed-loop round screens ~250,000 candidates from a 20-trillion space. A phenomenological, structure-motivated atomic-structure propensity index ($\Psi$) narrows the high-performance set to ~400 candidates, from which four are synthesized for model updating. Across three rounds, 10 of 12 AI-selected P2 cathodes surpass the Pareto front constructed from the collected literature data. The best cathode delivers 203 mAh $g^{-1}$ at 0.1 C, 98.9% retention after 100 cycles at 1 C, and 0.009% average capacity decay per cycle over 4000 cycles at 20 C. Atomic-resolution STEM reveals Cu-rich coherent atomic layers whose localized strain fields are consistent with pinning $TMO_2$ slabs and suppressing irreversible phase transitions, providing a structural basis for long-life $Na^+$ storage.

## Teaser

A lifecycle-aware AI workflow finds sodium-ion cathodes that combine high capacity with long cycle life.

# MAIN TEXT

## INTRODUCTION

The global imperative to decarbonize energy systems hinges on the development of high-performance electrical energy storage(*1*). Lithium-ion batteries (LIBs), currently the most popular and mature energy storage technology, face long-term constraints in low-carbon grid due to the limited lithium resources and inherent safety risks(*2, 3*). Sodium-ion batteries (SIBs) represent a promising and cost-effective alternative to LIBs for large-scale energy storage, due to the natural abundance and low cost of sodium resources(*4, 5*). P2-type layered oxides represent a promising cathode class for SIBs, exhibiting high specific capacity and favorable $Na^+$ ion diffusion channels that enable rapid ion transport(*6, 7*). However, their practical deployment is hindered by persistent challenges, including rapid capacity fade and voltage decay. These issues arise mainly from detrimental phase transitions, the accumulation of internal stress, and the loss of structural integrity during electrochemical cycling. These degradation modes can be alleviated by compositional and microstructural engineering. Strategies including aliovalent doping, morphology control, and high-entropy designs serve to stabilize the layered framework and moderate cation rearrangement. Yet these approaches typically require tightly coupled tuning of composition and synthesis conditions, and high-entropy design in particular expands the search into a vast combinatorial space that is difficult to optimize by trial-and-error(*8-13*). Moreover, electrochemical performance is governed not only by composition but also by the intricate coupling among composition, synthesis processing, and cycling protocols, which together define the full lifecycle that dictates structural evolution(*7, 14*). Exploring this multidimensional design space through conventional experimental approaches remains inefficient and often impractical, highlighting the need for more rational and accelerated design paradigms(*5, 14-18*).

Artificial intelligence (AI) offers a powerful means to accelerate the discovery of advanced cathode materials(*12, 19-22*). However, two challenges remain in AI-guided discovery of multicomponent P2 layered oxides. First, the black-box selection problem arises when models identify numerous high-scoring candidates with limited structural guidance for experimental prioritization (*19, 21, 23*). Second, the interpolation trap occurs as models are typically trained on literature data from $\leqslant 5$-elements $Na_xTMO_2$ systems (TM: transition metal), causing them to propose incremental variants near the existing composition-performance manifold rather than identifying truly disruptive compositions capable of advancing the capacity-retention Pareto front (*12, 19-22, 24*). These challenges are compounded by the strong dependence of electrochemical performance on synthesis conditions and cycling protocols. A practical discovery framework therefore requires accurate composition-processing-cycling protocol (CPP) prediction, a clear rationale for candidate selection, and iterative experimental validation. CPP-conditioned prediction also enables candidate compositions to be evaluated under specified synthesis and operating conditions, providing a common basis for performance comparison and subsequent material selection. This motivates the integration of lifecycle-aware learning with structure-motivated selection and experimental feedback.

Here we propose an active learning discovery framework for P2 layered oxides that integrates lifecycle-aware performance prediction with a structure-motivated candidate filter. The staged down-selection starts from a ~20-trillion candidate space and uses our lifecycle-aware synergistic attention network (LaSAN) combined with a deep active optimization with neural-surrogate-guided tree exploration (DANTE) search to rapidly concentrate the search into a predicted high capacity-retention Pareto region (Fig. 1A). In each round, roughly 250,000 candidates are screened to map this region. The atomic-structure propensity index ($\Psi$) then prioritizes approximately 400 candidates within the predicted high-performance region. From the predicted candidates, four were synthesized and fed back to update the training set per iteration. Iterating this closed loop for three rounds, all twelve resulting materials were confirmed as phase-pure P2-type layered oxides ($P6_3/mmc$) by Rietveld refinement. Upon electrochemical evaluation, ten of the twelve cathodes occupied positions beyond the literature-derived capacity–retention frontier in the compiled comparison. The leading cathode combines high discharge capacity and cycling stability with Cu-enriched atomic structures revealed by electron microscopy.

# RESULTS

## Lifecycle-Aware Active Learning Framework

To implement the workflow in Fig. 1, we build a lifecycle-aware active learning framework in P2 layered oxides(*12, 19-22*). We encode the cathode lifecycle as a composition-processing-protocol (CPP) descriptor paired with measured performance (P), forming a complete CPPP dataset (Fig. 1B). The literature CPPP dataset comprises benchmark data (228 discharge-capacity and 191 cycle-retention records) and new data (43 discharge-capacity and 29 cycle-retention records). Benchmark data were used for initial LaSAN model development. New data were subsequently collected and evaluated using the initial models before being incorporated into the next training round. Using this CPPP dataset, we train a Lifecycle-aware Synergistic Attention Network (LaSAN) to learn $P=f(CPP)$ for the capacity-retention trade-off (Fig. 1C). LaSAN predicts two targets, initial discharge capacity at 0.1C and 100-cycle capacity retention at 1C, enabling rapid screening of layered oxides (fig. S1). To navigate the vast CPP design space, we adopt each DANTE’s tree node as a candidate CPP setting (Fig. 1D)(*25*). Guided by the LaSAN model, node expansion is driven by a selection score based on predicted improvement while balancing exploration under limited data(*26*).

The electrochemical performance of layered oxides depends on CPP and the associated structural evolution during cycling. We therefore introduce the atomic-structure propensity index ($\Psi$) as a phenomenological, composition-based score for candidate selection (Fig. 1E). $\Psi$ was designed to favor two structural characteristics: a predominantly single-phase P2 framework and the possibility of local cation rearrangement within the layered structure. The score combines the variance of binary mixing enthalpies and cationic potentials with entropy and mixing-enthalpy penalties, providing a structure-motivated criterion for prioritizing candidates within the high-performance region predicted by LaSAN (*4, 17, 18, 27-30*). Experimental characterization was subsequently performed to examine whether the selected candidates indeed exhibited the targeted phase composition and local atomic structures.

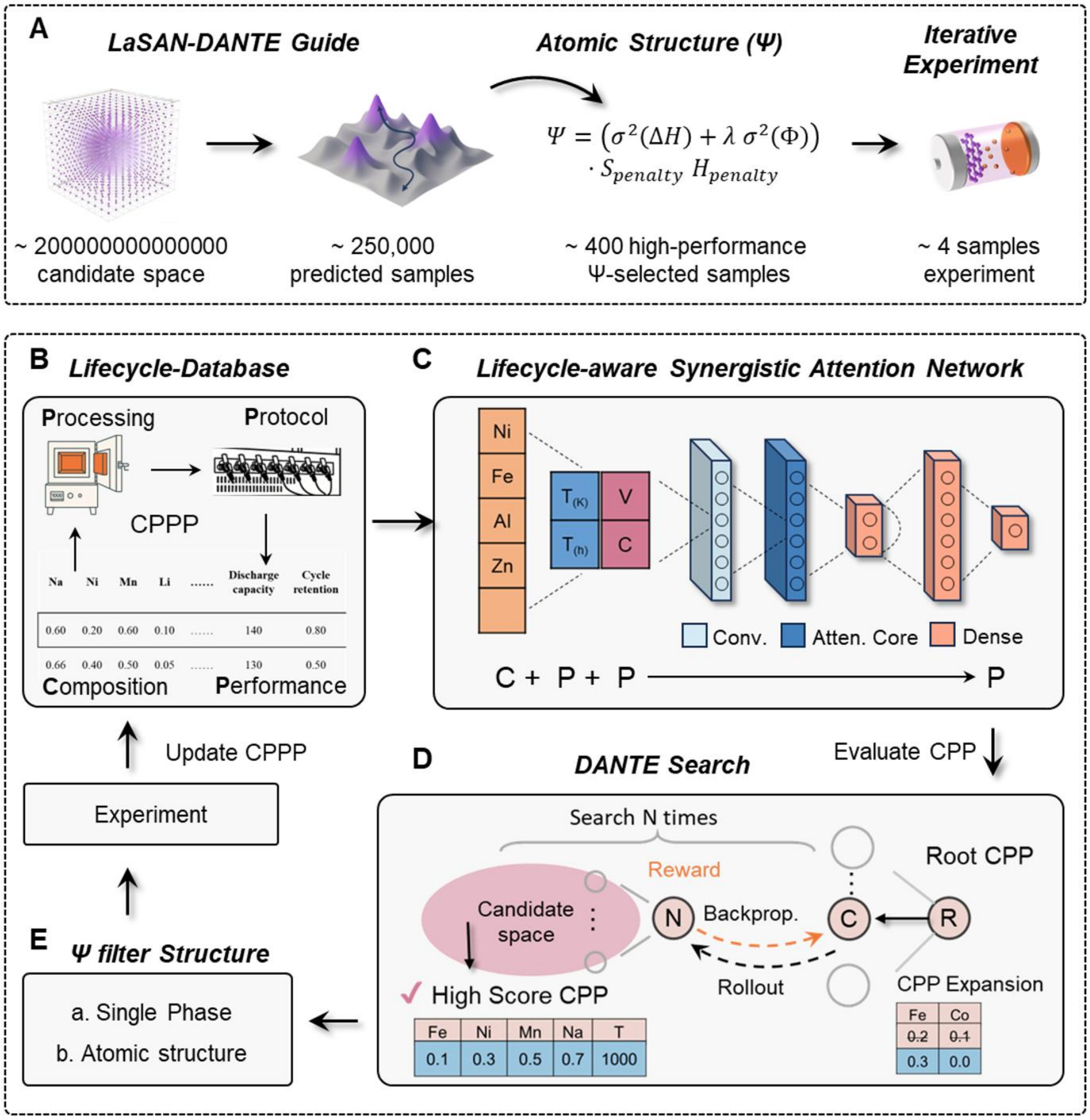

**Fig. 1. Overview of the active learning workflow. (A)** Filtering process. A 20-trillion grid constrained to 11 elements is explored by LaSAN-DANTE. Candidates in the predicted high-performance region are further filtered by Ψ, and four compositions are selected for synthesis in each round. The lifecycle deep active learning framework mainly consists of the following components: **(B)** lifecycle data collection; **(C)** Constructing the LaSAN model for prediction; **(D)** DANTE search; **(E)** Ψ filtering the candidate space and selecting for experiments; updating the experimental results to the dataset and conducting a complete loop.

## Lifecycle-Aware Synergistic Attention Network

The efficiency of an active-learning loop depends on the accuracy of its surrogate model(*31, 32*). This is challenging for P2-type cathodes because electrochemical performance (P) is not a single-valued function of composition (C) or a DFT-relaxed structure. Standard models often assume P=f(C) and often fail as performance strongly depends on composition-processing-protocol (CPP) conditions(*20, 31, 33*). The same $Na_xTMO_2$ composition can show very different capacity retention when the calcination temperature changes or when the cut-off voltage shifts(*13, 30, 34*). Conversely, different compositions often tolerate only narrow processing and cycling windows before the layered framework becomes unstable. This behavior reflects lifecycle-driven, dynamic structural evolution rather than a static property of the pristine phase.

To capture this dependence, we curated a lifecycle dataset from the literature and divided it into two parts: benchmark data and new data. Benchmark data comprise 228 discharge-capacity records and 191 cycle-retention records collected before February 2025, and were used to develop the initial LaSAN models. New data comprise 43 discharge-capacity records and 29 cycle-retention records collected before June 2025 (Fig. 2A). These records were not used in the initial training and were first used to evaluate model transferability before being incorporated into the subsequent model updates. Across both tasks, the dataset covers 187 distinct processing–protocol (PP) settings, including 118 for capacity and 106 for retention. Notably, 86 capacity records and 43 retention records involve compositions reported under multiple PP settings (Fig. 2A), highlighting the importance of experimental conditions in performance prediction.

The literature data are concentrated in specific composition–processing regions: 240 of the 491 task records were calcined at 900°C for 12 or 15 h (Fig. 2B), while 263 records involve three non-Na elements, including 159 at 900°C (Fig. 2C). Only 23 records involve five non-Na elements, and none contain more than five, whereas all twelve experimentally selected cathodes contain more than five (Table 1). Testing conditions introduce further variation: even at the commonly reported rates of 0.1 C for capacity and 1 C for retention, the corresponding benchmark records span 28 and 23 distinct voltage windows, respectively (Fig. 2, D to I). These coupled variations and uneven data coverage motivate CPP-conditioned prediction and experimental exploration of more complex cathode compositions.

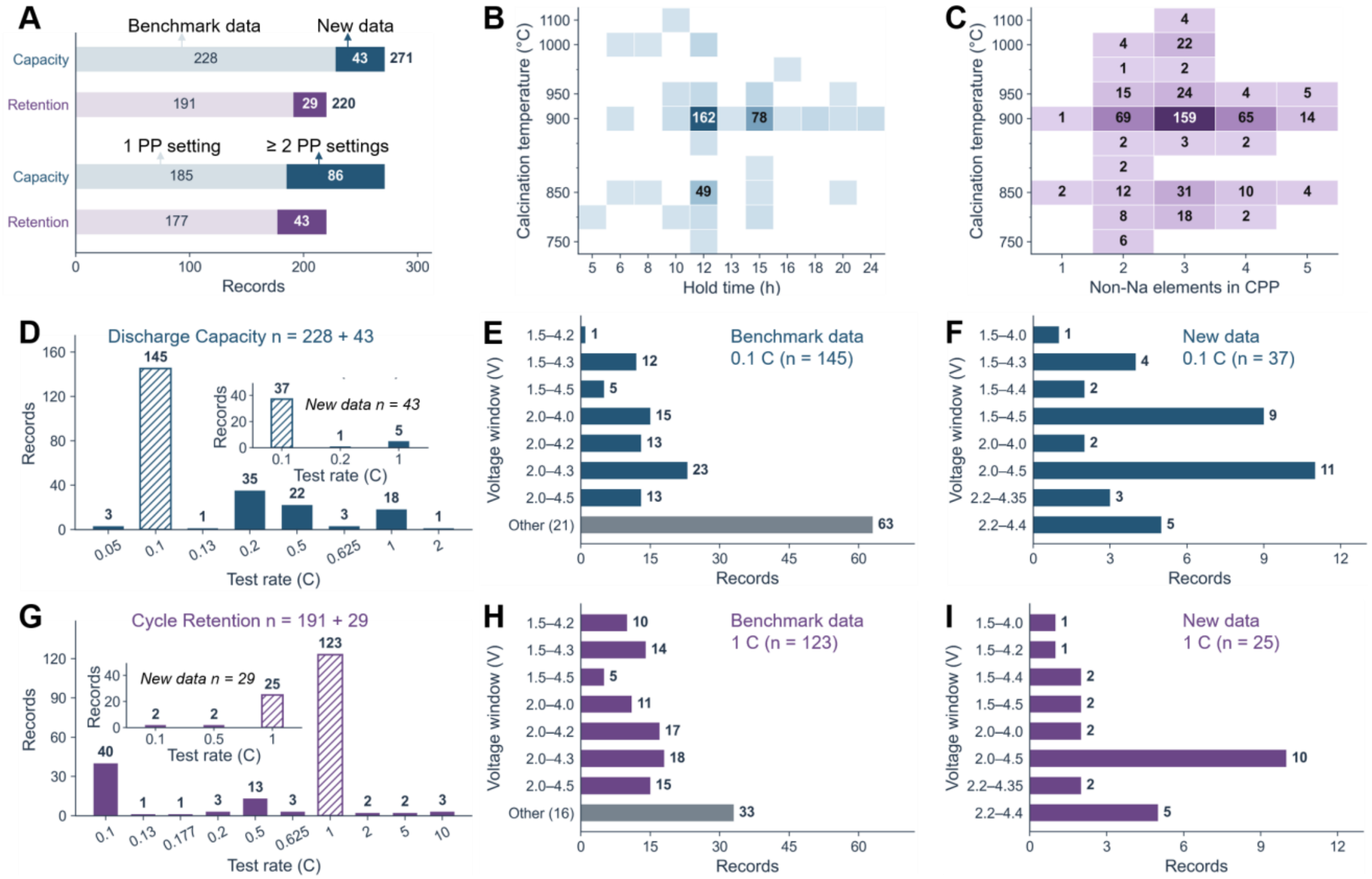

**Fig. 2. Composition, processing, and cycling protocols in the literature CPPP dataset.** **(A)** The upper bars show the numbers of discharge capacity and cycle retention records in the benchmark and new data. For each performance measure, the lower bars group records by whether the same composition was reported under one or at least two distinct processing-and-protocol settings. **(B)** Record counts by calcination temperature and hold time. **(C)** Record counts by calcination temperature and the number of non-Na elements in the composition. Both heat maps include discharge capacity and cycle retention records. **(D)** Test rates for discharge capacity in the benchmark data, with the new data in the inset. **(E)** and **(F)** Voltage windows for discharge capacity at 0.1 C in the benchmark data ($n = 145$) and new data ($n = 37$), respectively. **(G)** Test rates for cycle retention in the benchmark data, with the new data in the inset. **(H)** and **(I)** Voltage windows for cycle retention at 1 C in the benchmark data ($n = 123$) and new data ($n = 25$), respectively.

Feature ablation demonstrates the importance of lifecycle information for both performance targets (Fig. 3A and figs. S2 and S3). Including processing and protocol descriptors increased the mean cross-validation $R^2$ of LaSAN from 0.49 to 0.87 for discharge capacity and from 0.67 to 0.88 for cycle retention. The larger improvement in capacity prediction ($\Delta R^2 = 0.38$) highlights the strong dependence of reported discharge capacity on processing and testing conditions. These results establish the value of CPP-conditioned prediction for evaluating P2 cathodes across heterogeneous experimental conditions(*35*).

To meet this challenge, we developed the Lifecycle-aware Synergistic Attention Network (LaSAN). LaSAN is designed to learn high-order, non-additive interactions across CPP descriptors, and to model interactions among composition, processing, and cycling protocols (Figs. 1, B and C). We use an ensemble of high-performing LaSAN models to improve robustness and to provide uncertainty estimates for active learning. We evaluated LaSAN against 16 baselines spanning linear, kernel, tree-based, and neural-network models (Fig. 3A and figs. S4 to S6). In 10-fold cross-validation, LaSAN achieves a mean $R^2$ of 0.88 and MAPE of 5.8% for cycle-retention prediction (Fig. 3A), outperforming all competing approaches.

Fig. 3B summarizes LaSAN’s predictive accuracy for cycle retention (left) and discharge capacity (right). The upper panels show fitting and prediction results for a representative training–validation split of benchmark data. The lower panels include predictions from ten-fold cross-validation of benchmark data (open circles), predictions for new data (purple circles), and predictions for the 12 cathodes synthesized over three experimental rounds (red stars). In ten-fold cross-validation, each record was predicted using a model trained on the other nine subsets. On the representative validation split, the LaSAN models achieve $R^2=0.94$ for retention and $R^2=0.98$ for capacity (MAPE 2.6% and 7.9%, respectively). On external validation, the LaSAN models reach MAPE = 11.5% (29 new records in literature) and 4.8% (12 synthesized cathodes) for retention, and MAPE = 9.2% (43 new records in literature) and 5.2% (12 synthesized cathodes) for capacity. These consistently strong results on truly out-of-distribution (OOD) samples demonstrate that LaSAN effectively captures the underlying physical trends (Table 1 and figs. S7 to S10). These evaluations support the predictive accuracy of LaSAN across literature measurements and experimentally selected cathodes.

Beyond validating prediction accuracy, the LaSAN models enable conditional prospecting that exposes how lifecycle conditions reshape the design landscape. We focus on the Ni-Fe-Mn subspace because Ni and Fe are the primary redox-active centers that determine capacity. Using the final LaSAN model, we predicted a composite performance score over the Ni-Fe-Mn subspace (Fig. 3C) under two fixed background settings. When the remaining parameters were fixed to the most frequent setting in the benchmark dataset, the high-score region (red area) was narrow. When the same map was recomputed under the AI-selected CPP variables, the accessible high-score window expanded markedly and the landscape shifted upward, with the overall score increasing by 9%. This shift shows that performance gains come from co-optimizing lifecycle CPP variables that reshape the viable operating window for the same redox-active subspace. This observation motivates a search strategy that treats CPP variables as a single lifecycle hyperspace, rather than optimizing composition alone.

**Table 1 Compositions and properties of P2-type cathodes derived from active learning and out-of-distribution validation.**

| ID | Composition | | | | | | | | | | | Retention (%) | | | Capacity (mAh $g^{-1}$) | | |
|---|---|---|---|---|---|---|---|---|---|---|---|---|---|---|---|---|---|
| | **Na** | **Ni** | **Fe** | **Mn** | **Cu** | **Ti** | **Li** | **Co** | **Mg** | **Zn** | **Al** | **Exp.** | **Pred.** | **Pred. unc.** | **Exp.** | **Pred.** | **Pred. unc.** |
| R1-1 | 0.70 | 0.03 | 0.06 | 0.75 | 0.03 | 0.02 | 0.01 | | 0.03 | 0.04 | 0.03 | 79.86 | 83.15 | 7.69 | 188.00 | 175.25 | 9.06 |
| R1-2 | 0.70 | 0.14 | | 0.61 | 0.03 | 0.05 | 0.07 | 0.10 | | | | 91.64 | 87.98 | 4.45 | 162.57 | 175.03 | 9.14 |
| R1-3 | 0.70 | 0.21 | 0.07 | 0.62 | 0.02 | | 0.01 | | 0.07 | | | 88.74 | 88.57 | 3.79 | 174.47 | 174.24 | 7.66 |
| R1-4 | 0.69 | 0.14 | 0.27 | 0.37 | 0.07 | 0.02 | 0.01 | | 0.10 | 0.01 | 0.01 | 88.56 | 89.82 | 4.21 | 182.26 | 164.48 | 8.95 |
| R2-1 | 0.69 | 0.19 | | 0.64 | 0.03 | | | 0.11 | | 0.01 | 0.02 | 85.10 | 88.69 | 3.42 | 192.52 | 173.73 | 8.37 |
| R2-2 | 0.70 | | 0.15 | 0.50 | 0.01 | | 0.02 | 0.22 | 0.10 | | | 86.87 | 89.46 | 4.01 | 181.42 | 177.52 | 6.03 |
| R2-3 | 0.67 | 0.20 | 0.12 | 0.36 | 0.06 | 0.02 | 0.04 | 0.05 | 0.07 | 0.04 | 0.04 | 77.73 | 89.83 | 5.05 | 204.58 | 175.48 | 8.78 |
| R2-4 | 0.70 | 0.04 | 0.10 | 0.65 | 0.01 | 0.02 | 0.02 | 0.14 | 0.02 | | | 92.62 | 83.66 | 4.14 | 180.11 | 178.27 | 6.57 |
| R3-1 | 0.70 | 0.03 | 0.07 | 0.70 | 0.04 | 0.02 | 0.01 | 0.10 | 0.02 | | 0.01 | 93.18 | 90.49 | 3.79 | 192.06 | 195.85 | 13.20 |
| R3-2 | 0.69 | 0.01 | 0.16 | 0.54 | 0.03 | 0.05 | 0.02 | 0.09 | 0.07 | | 0.03 | 90.14 | 88.85 | 5.51 | 191.19 | 195.35 | 14.11 |
| R3-3 | 0.70 | 0.23 | 0.06 | 0.40 | 0.06 | 0.08 | | 0.06 | 0.02 | 0.07 | 0.02 | 88.10 | 86.68 | 5.60 | 185.37 | 194.63 | 11.72 |
| **R3-4** | **0.66** | **0.20** | **0.07** | **0.66** | **0.03** | | | | | **0.01** | **0.03** | **98.85** | **89.29** | **3.45** | **203.04** | **200.20** | **14.54** |
| Li0.25-OOD | 0.67 | | | 0.67 | | | 0.25 | 0.08 | | | | 92.19 | 85.26 | 5.62 | 175.00 | 161.36 | 8.91 |
| Ni0.35-OOD | 0.67 | 0.35 | | 0.50 | | | | 0.10 | | | 0.05 | 71.07 | 76.39 | 9.19 | 156.31 | 141.34 | 6.34 |
| Mg0.28-OOD | 0.67 | | | 0.72 | | | | | 0.28 | | | 71.37 | 82.46 | 6.88 | 163.00 | 133.09 | 9.66 |
| Ni0.38-OOD | 0.76 | 0.38 | | 0.62 | | | | | | | | 46.90 | 42.04 | 10.76 | 147.10 | 145.94 | 6.22 |

## Guiding Discovery in a Lifecycle Hyperspace

The rational design of P2-type cathodes confronts a combinatorial challenge of astronomical proportions. Armed with the high-fidelity LaSAN model, we initiated an active learning campaign to navigate the ~20-trillion-candidate design space, which spans 11 elemental substitutions and key synthesis parameters. Our search strategy was twofold. We first leverage LaSAN’s validated predictive accuracy to enable efficient exploration and then apply a structure-informed filter $\Psi$ to steer selection within the high-performance region. This strategy combines LaSAN-guided performance search with $\Psi$-based candidate prioritization.

To execute this search, we employed DANTE, a state-of-the-art tree-search algorithm adept at high-dimensional exploration(*25*). The LaSAN model functions as the expert navigator, providing the high-fidelity predictions that guide DANTE's search. Our active learning loop unfolded over three iterative rounds, with each round assessed ~250,000 candidate materials. The initial LaSAN models guided the first experimental round. After evaluation on new data, the additional literature records and four measurements from round 1 were incorporated into the models for round 2. The four measurements from round 2 were subsequently used to update the models for round 3. Four formulations were synthesized and tested in each round. The predicted Pareto front changed across the three search rounds (figs. S11 to S13). Near 90% predicted retention, the capacity increased from approximately 180 to 200 mAh $g^{-1}$ between rounds 1 and 3 (Fig. 3D). The measured capacity–retention trade-off after 4, 8, and 12 experiments is presented in fig. S14. Within the predicted high-performance region, we applied the atomic-structure propensity index ($\Psi$) as an additional selection criterion, using a threshold of 0.87 derived from the literature data. Approximately 400 candidates passed this filter in each round, from which four were selected for synthesis and testing. The calculation of $\Psi$ is provided in the Methods.

The Uniform Manifold Approximation and Projection (UMAP) embedding integrates the literature set with model-proposed candidates and experimentally tested samples across three iterations (Fig. 3E). The initial literature dataset (grey) occupies a relatively localized region, reflecting the existing research focus. The first search round (R1, orange) identified a performance frontier with limited diversity, with candidates R1-1, R1-2, and R1-3 clustering near the literature data. However, it also highlighted a strategically distinct candidate (R1-4), which explored a less common, low-manganese ($Mn < 0.5$) region, hinting at an alternative design pathway. Round 2 identifies R2-1 as a new high-performance anchor (Fig. 3E, red star). Leveraging the updated LaSAN model, round 3 expands into a broader region and yields the champion composition R3-4 (dark red). This progression, from the literature cluster to R1-4, then to R2-1, and finally to R3-4, shows a strategic exploration of the search.

All twelve AI-selected cathode materials were synthesized as phase-pure P2-type structures, with their crystallinity and phase purity confirmed by X-ray diffraction analysis (space group $P6_3/mmc$, figs. S15 to S26 and tables S1 to S12) following the $\Psi$ filter step. In electrochemical screening, 10 of them shift the capacity-retention trade-off beyond the literature frontier (Fig. 3F), indicating that the loop consistently identifies compositions that improve stability without sacrificing capacity. Notably, the best-performing sample R3-4 ($Na_{0.66}Ni_{0.2}Fe_{0.07}Mn_{0.66}Cu_{0.03}Zn_{0.01}Al_{0.03}O_2$) delivers a discharge capacity approximately 70% higher and 100-cycle retention approximately 155% higher than the best reported values in literature at the capacity-retention frontier.

These literature measurements were obtained under different processing and cycling conditions. To establish a common performance reference, we used the LaSAN models to predict the performance of literature compositions under the same processing conditions and task-specific cycling protocols used for our experimental samples (fig. S27). Under these matched conditions, 11 of the 12 experimentally measured cathodes lay beyond the model-predicted literature Pareto frontier. R3-4 simultaneously exceeded the highest predicted literature capacity (186.84 mAh $g^{-1}$) and retention (91.76%), reaching 203.04 mAh $g^{-1}$ and 98.85%, respectively. This protocol-conditioned comparison enables a more consistent assessment of composition-dependent performance and supports the use of lifecycle-aware modeling for experimental candidate selection.

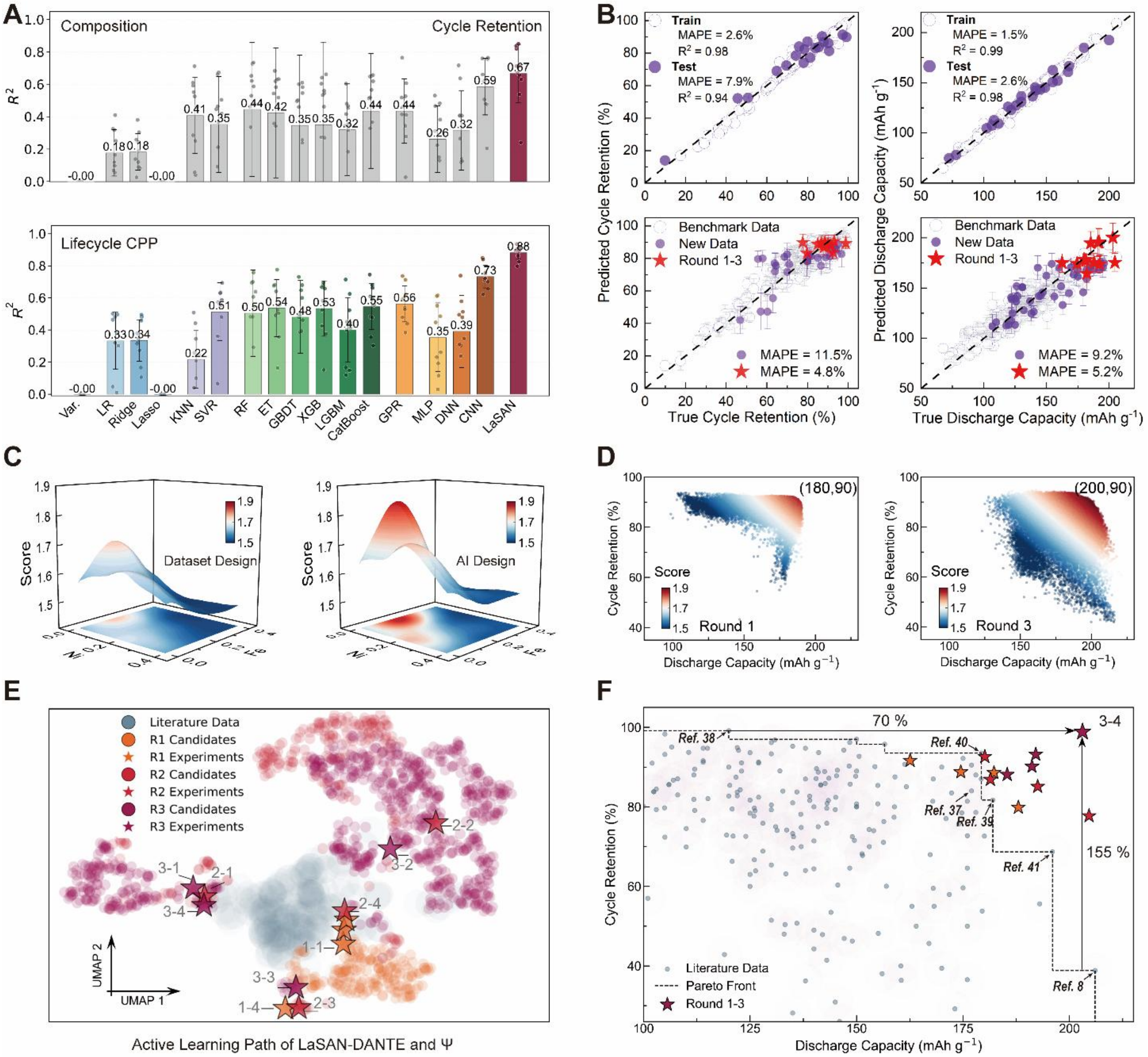

**Fig. 3. Surrogate model performance and experimental validation.** **(A)** Cross-validated accuracy for predicting 100-cycle capacity retention. Upper panel: composition-only inputs. Lower panel: composition-processing-protocol inputs. **(B)** Parity plots for cycle retention (left) and discharge capacity (right). **Top row:** in-distribution performance on a fixed train-test split of the benchmark data. **Bottom row:** transfer evaluation on data excluded from training. Open circles denote cross-validated predictions in the benchmark data (each sample predicted out-of-fold). Purple points denote newly collected literature records not used for training. Red stars denote the 12 cathodes synthesized and tested in this work (three rounds). **(C)** Response surface of the comprehensive performance score as a function of Ni-Fe and Mn, with other variables fixed to high-frequency settings. **(D)** Examples of candidates proposed in the first and third rounds. **(E)** UMAP results. **(F)** Capacity-retention scatter plot comparing literature data with the 12 experimentally tested samples from this work(*8, 37-41*).

## Electrochemical Performance Evaluation

Separate LaSAN models guided the selection of cathode formulations across three rounds of experimental synthesis and testing. Their electrochemical performance is summarized in Fig. 4. The galvanostatic charge-discharge performance of the twelve samples prepared in these rounds was first evaluated at 0.1 C (1 C = 140 mA $g^{-1}$) (Fig. 4A and figs. S28 to S30). Subsequently, cycling stability under practical conditions was assessed at 1 C, and the comparative results are presented (Fig. 4B and figs. S31 to S33). Among these samples, R3-4 exhibited the most stable cycling performance at 1C, retaining 98.85% of its initial capacity after 100 cycles. As the champion material emerging from this filter process, R3-4 ($Na_{0.66}Ni_{0.2}Fe_{0.07}Mn_{0.66}Cu_{0.03}Zn_{0.01}Al_{0.03}O_2$) was therefore selected for further detailed investigation. In the SHapley Additive exPlanations (SHAP) analysis of the LaSAN model for the cycle retention (Fig. 4C), Cu stood out to show a strong positive contribution. To examine the contribution of Cu to cycling stability, we prepared a Cu-free counterpart $Na_{0.66}Ni_{0.2}Fe_{0.07}Mn_{0.69}Zn_{0.01}Al_{0.03}O_2$ by replacing Cu with Mn. Under identical testing conditions, the Cu-free sample delivered a higher initial specific capacity of 206.8 mAh $g^{-1}$ (fig. S34), yet exhibited markedly inferior cycling stability (fig. S35). The R3-4 cathode retained 89.7% of its capacity after 50 cycles at 0.1 C, compared to 79.8% for the Cu-free sample (Fig. 4D). The R3-4 electrode demonstrated high kinetic reversibility, regaining 95.2% of its original capacity upon returning to 0.5 C after high-rate test (Fig. 4E). This improved kinetics is corroborated by its higher $Na^+$ diffusion coefficients, which were determined by galvanostatic intermittent titration technique (GITT), along with lower interfacial impedance relative to the Cu-free (figs. S36 to S38). The R3-4 cathode also demonstrates exceptional long-term cycling durability, maintaining 70.2% capacity retention after 1200 cycles at 10 C, substantially higher than the 61.1% retention of the Cu-free sample (Fig. 4F). Even under extreme conditions at 20 C rate for 4000 cycles long cycle test, R3-4 exhibits an ultralow average capacity decay of 0.009% per cycle (figs. S39 to S40). The integrated performance of the R3-4 cathode, which combines high-capacity retention, excellent rate capability, and outstanding cycling stability, not only exceeds that of the control sample but also compares favorably with recently reported layered oxide cathodes (table S13). To evaluate practical applicability, a 1.5 Ah pouch-type cell was assembled. It exhibited a gravimetric energy density of 171.3 Wh $kg^{-1}$ based on the total pouch mass (table S14). The full cell demonstrated a capacity retention of 94.2% over 300 cycles at 0.5 C, along with stable voltage profiles (Fig. 4, G to H), indicating robust electrochemical reversibility and cycling stability.

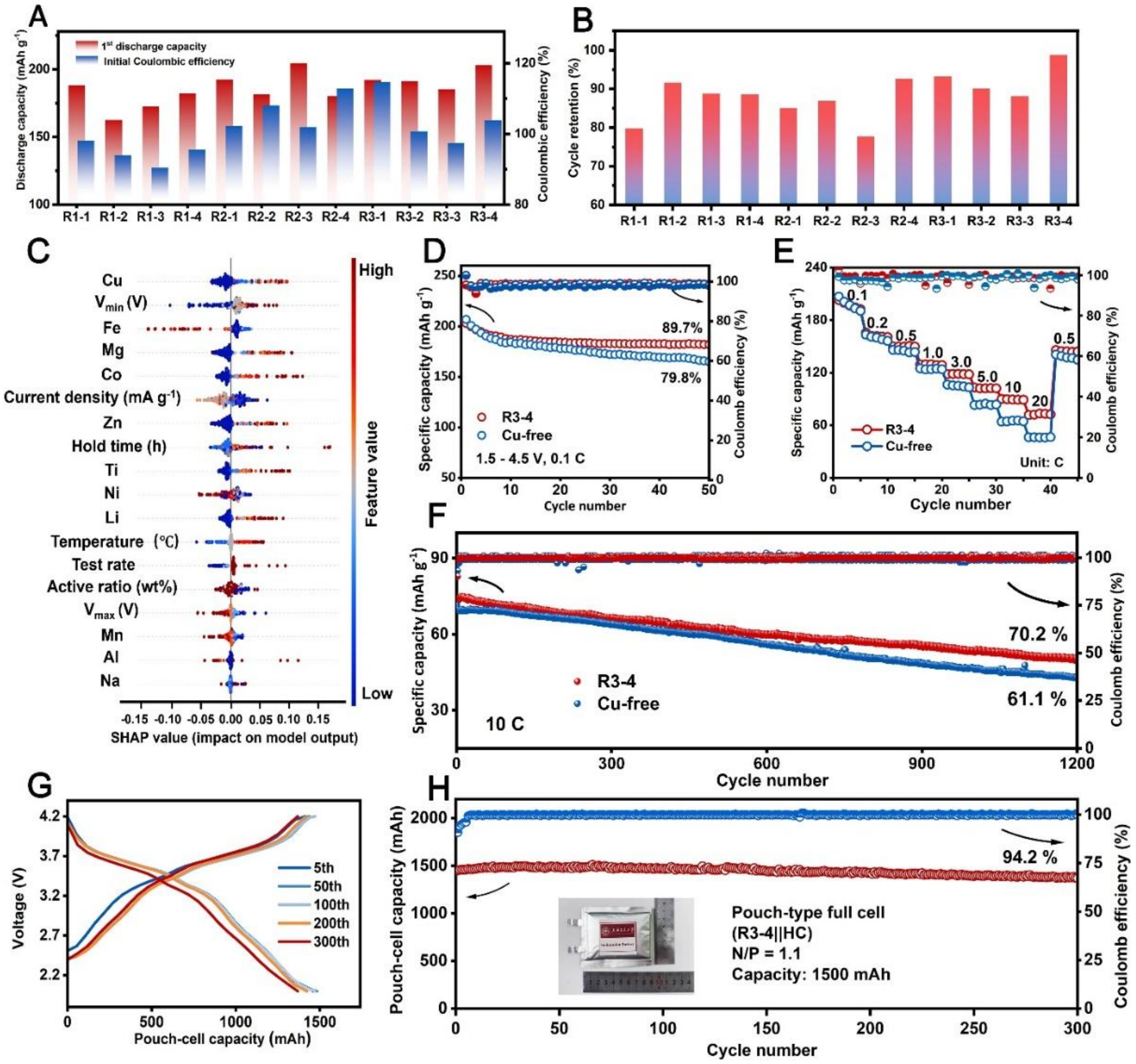

**Fig. 4. Electrochemical Performance.** **(A)** Initial discharge specific capacity and corresponding Coulombic efficiency at 0.1 C. **(B)** Cycle retention at 1 C for 100 cycles. **(C)** SHAP value analysis for cycle retention. Comparison of electrochemical performance between R3-4 and Cu-free samples: **(D)** cycling at 0.1 C, **(E)** rate capability, and **(F)** long-term cycling at 10 C. **(G)** The charge-discharge curves of R3-4 against hard carbon at 0.5 C in pouch-cells. **(H)** Cycling stability of a 1.5 Ah pouch-type full cell. The inset is a photo of an assembled pouch-type full cell.

## Lifecycle Evolution of Atomic Architectures

To verify the critical role of the unique architecture and resulting functional advantages, a comparative study was conducted on the Cu-free and R3-4 cathodes. X-ray diffraction combined with Rietveld refinement confirmed that the materials adopt a phase-pure P2-type structure (fig. S41 and table S15), and their compositions were verified by inductively coupled plasma atomic emission spectroscopy (table S16). For R3-4, the (002) and (004) diffraction peaks shift to lower angles (Fig. 5A), indicating a distinct expansion of the lattice along the c-axis, while the invariant (100) peak confirms that the in-plane lattice remains intact. The peak shifts indicate increased interlayer spacing in R3-4. Scanning electron microscopy (SEM) images reveal that both cathodes comprise well-crystallized plate-like microparticles with uniform elliptical morphology, averaging 2-3 μm in size (figs. S42 and S43). Atomic-resolution high-angle annular dark-field scanning transmission electron microscopy (HAADF-STEM) imaging along the [001] zone axis and corresponding Fast Fourier transform patterns confirm the phase purity, crystallographic orientation, and the P2-type structure (Fig. 5B), consistent with the hexagonal crystal morphology observed.

Atomic-scale structural insights were obtained through aberration-corrected scanning transmission electron microscopy. Cross-sectional HAADF-STEM imaging of the R3-4 cathode reveals periodic intra-particle heterogeneity, manifested as columns with distinct Z-contrast (Fig. 5, C and D). Combined with atomic-resolution EDS analysis, these contrast variations reveal localized Cu enrichment within the layered structure (Fig. 5, E, H, and I). Complementary ABF-STEM imaging resolves the coherent integration of the Cu-enriched regions with the surrounding layered framework (Fig. 5F). Geometric phase analysis (GPA) further reveals localized compressive lattice strain around the Cu-enriched atomic layers, suggesting a pinning effect that could constrain the relative sliding of adjacent $TMO_2$ slabs (Fig. 5G). Atomic-resolution EDS elemental mapping corroborates the homogeneous distribution of Mn, Ni, Fe, Al, and Zn, while clearly delineating the Cu-rich domains (Fig. 5, H and I). The coherent Cu-enriched regions and associated local strain may originate from lattice mismatch among the constituent cations within the $TMO_2$ slabs (*27*).

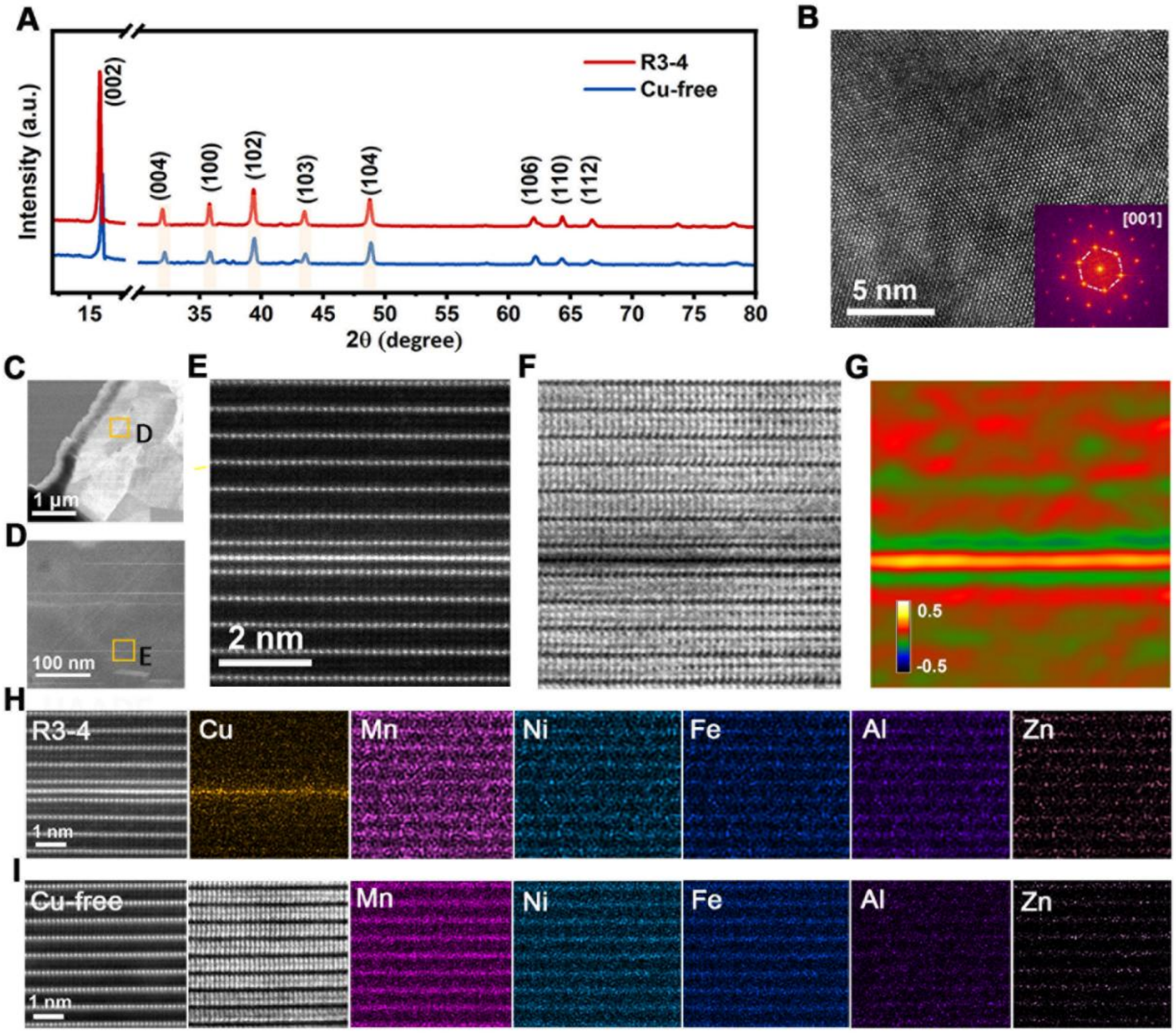

**Fig. 5. Structural characterization.** **(A)** XRD patterns of R3-4 and Cu free counterpart. **(B)** HAADF-STEM image of R3-4 sample along the [001] projection and corresponding selected area electron diffraction patterns. **(C)** Cross-sectional STEM image of R3-4 sample with a low magnification and **(D)** Cu-enriched region. **(E)** Atomic-resolution HAADF-STEM image. **(F)** Corresponding ABF image. **(G)** Local strain mapping of the Cu enriched region derived from geometric phase analysis. Atomic EDS mappings of element distributions in the **(H)** R3-4 and **(I)** Cu free counterpart.

To examine the charge-compensation mechanism, O K-edge mRIXS was performed on R3-4 and its Cu-free counterpart at different electrochemical states (Fig. 6, A to F). Both cathodes exhibit a characteristic oxidized-oxygen-related feature near 531 eV excitation and 523.7 eV emission after charging, with the feature remaining detectable in R3-4 during the second charge. These observations establish the involvement of lattice oxygen in the electrochemical response. Ex situ XANES measurements further show charge-dependent changes in the Ni and Fe K-edges ($Ni^{2+}/Ni^{4+}$ and $Fe^{3+}/Fe^{4+}$ redox couples), whereas the Cu K-edge exhibits only minor variation (Fig. 6, G to I). Together, these results identify Ni, Fe, and lattice oxygen as contributors to charge compensation and indicate a limited direct redox contribution from Cu.

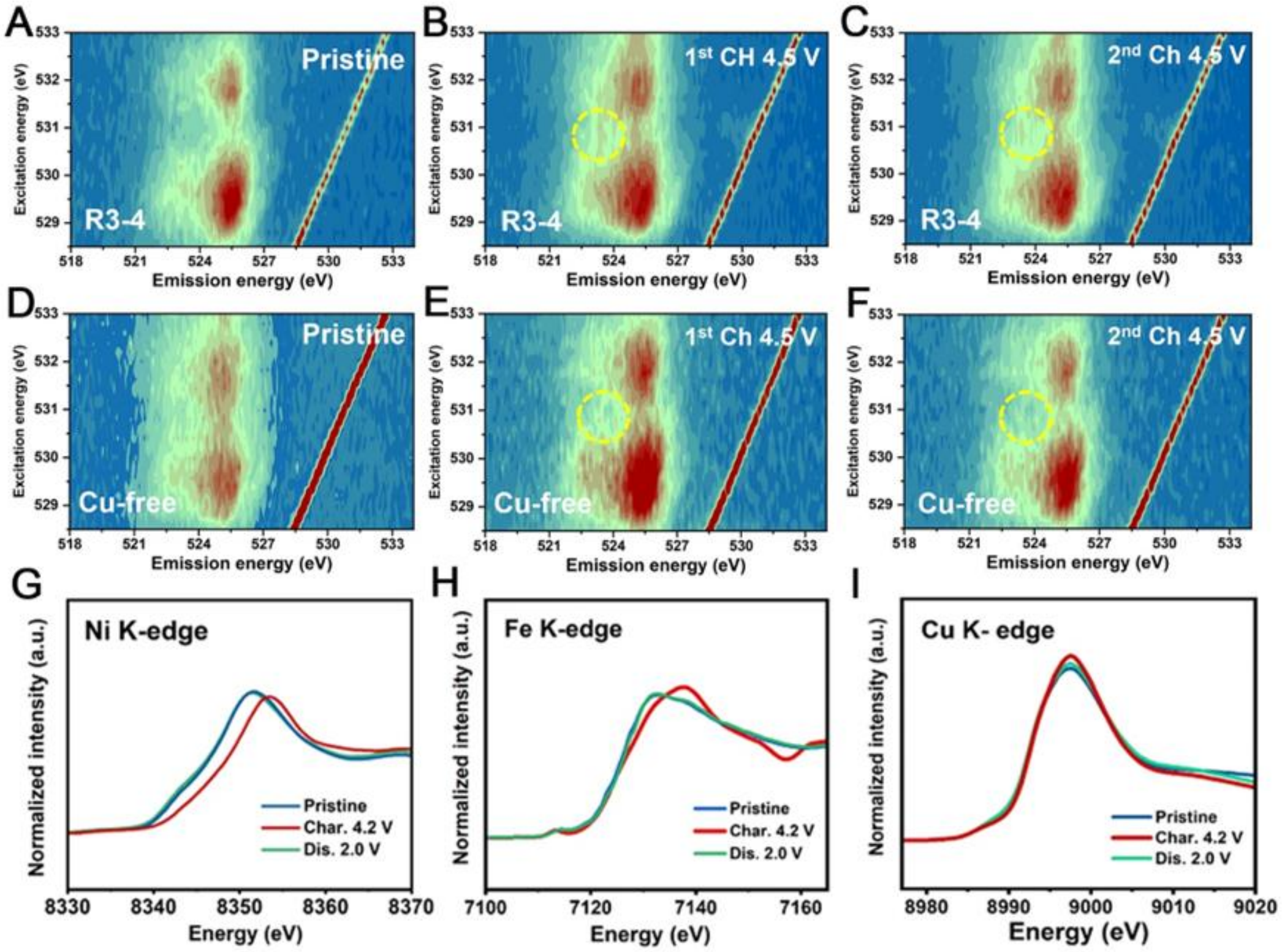

**Fig 6.** **(A-C)** The O K-edge mRIXS spectra of R3-4 at different states of charge. **(D-F)** The O K-edge mRIXS spectra of Cu-free at different states of charge. The ex-situ XANES spectra of R3-4 K-edge **(G)** Ni, **(H)** Fe, **(I)** Cu.

To assess the impact of lattice strain heterogeneity on structural evolution, *in situ* XRD was performed on both the R3-4 and Cu-free counterpart cathodes. During $Na^+$ (de)intercalation, both materials form a continuously evolving P2/O2 intergrowth structure via an intermediate OP4 phase, resulting in a reversible P2-OP4-P2 phase transition (Fig. 7, A and C). During charging, the (002) peak shifts to higher angles, indicating contraction along the c-axis. Concurrently, the (100) and (102) peaks migrate similarly due to transition metal oxidation and the consequent shortening of TM-O bonds. The two cathodes exhibit clearly divergent evolution in lattice parameters. Quantitative analysis shows that R3-4 exhibits markedly suppressed structural distortion at 4.2 V, with a c-axis contraction ($\Delta c$) of 1.76% and unit-cell volume shrinkage ($\Delta V$) of 1.71%, significantly lower than the 2.35% and 2.79% observed in Cu-free counterpart (Fig. 7, B and D). This attenuated structural response originates from the Cu-enriched atomic configuration, in which Cu-containing layers act as rigid pins that constrain slab gliding. This mechanism stabilizes the intermediate OP4 phase and effectively mitigates lattice strain through enhanced interlayer bonding and optimized $Na^+$ ion local coordination, aligning with the known role of $Na^+$ ion coordination in impeding TM layer gliding. Consequently, atomic-scale structural regulation not only improves phase-transition reversibility but also contributes to the exceptional cycling stability.

To determine whether the reduced lattice changes in R3-4 are accompanied by better preservation of the local coordination environment after cycling, we further examined the Mn K-edge XANES and EXAFS spectra of the two cathodes. XANES spectra at the Mn K-edge reveal fundamental differences between R3-4 and Cu-free after 100 cycles. The exceptional redox reversibility of R3-4 is confirmed by its nearly identical pristine and cycled spectra (Fig. 7E), and further supported by EXAFS analysis (Fig. 7F), which shows preserved Mn-O coordination distances with only minor degradation. In contrast, the Cu-free sample exhibits a visible shift of the Mn absorption edge to higher energy (Fig. 7G), indicating irreversible oxidation-state changes. Corresponding EXAFS analysis reveals a progressive distortion of the local coordination structure and increased disorder in Mn-O bonds upon cycling (Fig. 7H), consistent with the observed redox irreversibility.

To further elucidate the structural evolution of the materials, post-cycled R3-4 and Cu-free cathodes were disassembled and examined by SEM and elemental mapping (figs. S44 and S45). Direct observation via HAADF-STEM reveals that R3-4 retains a well-defined layered structure without microcrack formation even after prolonged cycling (Fig. 7I). In contrast, the Cu-free cathode exhibits severe intragranular cracking and obvious structural degradation (Fig. 7J), indicating insufficient mechanical stability during cycling. The distinct morphological preservation further underscores the role of the tailored Cu-enriched atomic architecture in maintaining electrode integrity. Collectively, these findings demonstrate that such architecture provides dual stabilization:

preserving local coordination environments while enabling highly reversible anionic redox chemistry.

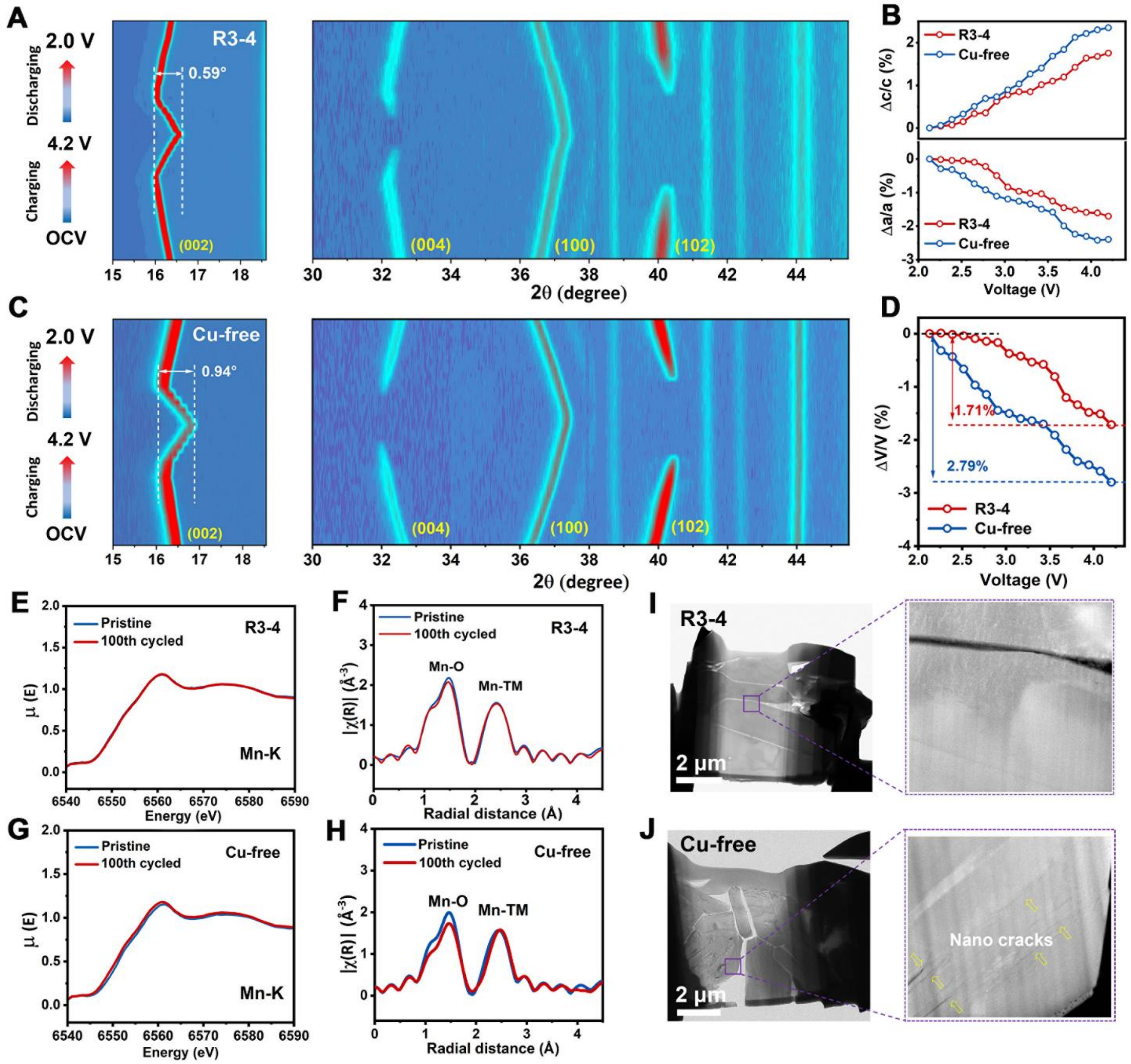

**Fig. 7. Structural evolution and redox mechanism. (A and C)** In situ XRD patterns of R3-4 and Cu free during first charge and discharge at 0.2 C. The variation of a-axis, c-axis, lattice parameters and unit-cell volume of **(B)** R3-4 and **(D)** Cu free. **(E)** XANES of Mn K-edge in pristine and 100th cycled R3-4 and **(G)** Cu free. **(F)** and **(H)** FT-EXAFS of Mn-k edge in pristine and 100th cycled R3-4 and h) Cu free. **(I)** Low-magnification and atomic resolution STEM image of R3-4 and **(J)** Cu free samples after 100 cycles.

## DISCUSSION

We introduce a lifecycle-aware, structure-filtered active-learning framework for the accelerated design of P2 layered cathodes. By integrating LaSAN with DANTE and applying the $\Psi$ feasibility screen, we efficiently explored a vast composition-processing space and experimentally validated ten cathodes that surpass the literature-derived capacity retention frontier. The candidate R3-4 delivers an ultra-high reversible capacity of 203.04 mAh $g^{-1}$ with 98.85% capacity retention after 100 cycles under practical conditions, and demonstrates remarkable cyclability, sustaining an unprecedented lifetime of 4000 cycles even at a high rate of 20 C. The structural and spectroscopic analyses reveal distinct contributions to cathode performance. Ni, Fe, and lattice oxygen participate in charge compensation, while Cu-enriched atomic layers and associated local strain correlate with suppressed lattice distortion, preserved Mn–O coordination, and improved cycling stability. Importantly, lifecycle-aware prediction captures the dependence of electrochemical performance on composition, processing, and operating conditions, enabling candidate compositions to be evaluated under specified experimental settings. The $\Psi$ index further provides a structure-motivated criterion for experimental selection within the predicted high-performance region. Collectively, this AI-enhanced conditional modeling approach coupled with hypothesis-guided filtering provides an interpretable and scalable paradigm for accelerated materials discovery in complex functional systems.

# MATERIALS AND METHODS

## Data Curation and Feature Engineering

To capture the holistic lifecycle of P2-type sodium-ion cathodes, we constructed a comprehensive dataset from historical literature. After data harmonization, each material was represented by an 18-dimensional lifecycle feature vector (CPP) comprising three domains: (1) elemental composition (encompassing Na, Ni, Fe, Mn, Cu, Li, Ti, Co, Mg, Zn, and Al); (2) synthesis processing parameters (calcination temperature, holding time, active ratio); and (3) operational cycling protocols (voltage window: Vmin and Vmax, current density, test rate).

Separate LaSAN models predict discharge capacity and cycle retention under the recorded CPP conditions. During candidate screening, capacity was evaluated at 0.1 C and 100-cycle retention at 1 C. We use 100-cycle retention as a practical early-stage proxy because it is one of the most consistently reported metrics in heterogeneous literature datasets, which improves data availability and reduces selection bias across different compositions, synthesis conditions and testing protocols. This choice is also consistent with recent battery AI studies on diverse ageing conditions, which show that early-cycle information can support reliable prediction of long-term degradation trends, while full-lifetime testing under broad condition coverage is prohibitively time-consuming and costly (for example, the MIX-100 setting predicts the 80% end-of-life point using the first 100 cycles) (*43*). Physically, early retention captures the onset of structural and interfacial degradation pathways (for example, phase-transition tendency, cation migration and accumulated irreversible damage) that often govern the later decay trajectory. In our workflow, this proxy is therefore used for high-throughput screening and ranking, and the long-cycle advantages are subsequently verified by dedicated experiments.

## Lifecycle-Aware Synergistic Attention Network (LaSAN)

LaSAN was developed as a high-fidelity surrogate model to map the non-linear CPP features to electrochemical performance. The architecture utilizes a backbone of stacked 1D residual convolutional blocks (Conv1d-ELU-GroupNorm) to extract local feature patterns. The core innovation is the integration of a multi-head self-attention mechanism, augmented with channel and exponential moving-average (EMA) attention modules. This design explicitly captures the cross-domain couplings and long-range dependencies between synthesis conditions, cycling protocols, and elemental interactions.

## Calculation of the atomic-structure propensity index ($\Psi$)

$$\sigma^2(\Delta H) = \frac{1}{P}\sum_{k=1}^{P}(\Delta H_k - \overline{\Delta H})^2 \tag{1}$$

$P$: The number of unique binary element pairs present in the candidate composition.

$\Delta H_k$: The binary mixing enthalpy value of the kth element pair.

$\Delta H$: The average value of the mixing enthalpies of all existing element pairs.

For each TM species we define the cationic potential $\Phi_i = \frac{z_i}{r_i}$ as in the Science work(*36*) (nominal valence $z_i$, Shannon radius $r_i$ for octahedral coordination):

$$\sigma^2(\Phi) = \frac{1}{\Phi_{Mn}^2}\sum_i C_i(\Phi_i - \overline{\Phi})^2 \tag{2}$$

$\overline{\Phi} = \sum_i C_i \Phi_i$ : This is the composition-weighted mean cationic potential.

$\Phi_{Mn} = \frac{z_{Mn}}{r_{Mn}}$ : This is the case when the TM layer elements are only Mn.

$$\Psi = (\sigma^2(\Delta H) + \lambda\, \sigma^2(\Phi)) \cdot S_{penalty}\, H_{penalty} \tag{3}$$

$\sigma^2(\Delta H) + \lambda\, \sigma^2(\Phi)$: This term combines chemical inhomogeneity (the variance of mixing enthalpy) and ionic-potential inhomogeneity (the variance of cationic potential). $\lambda$ is used to balance the contributions of ion potential variance and enthalpy variance. $\sigma^2(\Delta H)$ increase: The subset of cations is strongly driven to cluster or avoid each other, and there is significant conflict within the layer. The increase in $\sigma^2(\Phi)$ indicates a strong fluctuation in TM-O environments. Therefore, the system has the driving force to form a structure at the atomic scale.

$$S_{penalty} = exp(-k \cdot max(0, S_{mid} - S_{TM})) \tag{4}$$

This is the entropy penalty term. We define a relatively broad range of entropy as $S_{mid}$.

$$H_{penalty} = exp(-k \cdot max(0, \Delta H_{mix})) \tag{5}$$

This is the mixing enthalpy penalty term. $max(0, \Delta H_{mix})$: This term only takes effect when the total mixing enthalpy $\Delta H_{mix} > 0$. If $\Delta H_{mix} \leq 0$, this term is 0. $k$ used to adjust the intensity of the penalty.

The atomic-structure propensity index $\Psi$ combines the variance of binary mixing enthalpies and cationic potentials with entropy and mixing-enthalpy penalties. The descriptor was designed to favor compositions with a predominantly single-phase P2 framework and the possibility of local cation rearrangement. $\Psi$ was used to rank candidates within the high-performance region predicted by LaSAN. Phase composition and local atomic structures were subsequently examined by XRD and TEM.

## Material synthesis

All the cathode materials were synthesized by a high-temperature solid-state method. These stoichiometric raw materials ($MnO_2$, NiO, $Fe_2O_3$, MgO, CoO, ZnO, CuO, $TiO_2$, $Al_2O_3$, LiOH, and $Na_2CO_3$ precursor powders were mixed uniformly in an agate mortar. 3% excess $Na_2CO_3$ and 5% more LiOH were added to compensate for possible loss during calcination. The mixed precursors were subjected to ball milling for 8 hours, followed by drying. The dried powder was then pre-calcined at 550°C for 2 hours, followed by high-temperature calcination at 900 ℃ for 15 hours under ambient air atmosphere, with a heating rate of 5 ℃ $min^{-1}$. Upon returning to room temperature, the resulting samples were finely ground and then passed through a 200-mesh sieve. Subsequently, these processed samples were transferred to the glovebox filled with an argon atmosphere.

## Electrochemical measurements

The working electrode was prepared by homogenizing a slurry composed of active material, acetylene black (Hefei Kejing, China), and polyvinylidene fluoride (PVDF, 99%, Arkema) in a weight ratio of 80:10:10, dispersed in *N*-methyl-2-pyrrolidone (NMP, 99%, Alfa Aesar) using a Thinky ARE350 planetary mixer. The resulting slurry was uniformly coated onto an aluminum foil current collector and vacuum dried at 80 °C for 12 h to remove residual solvent. The active material loading was maintained at approximately 2 mg $cm^{-2}$. The dried electrode was subsequently calendered using a roller press under a controlled pressure of $5 \times 10^4$ N to ensure optimal electrode density and adhesion. The dry film was cut into a 14-mm circle for coin-cell assembly after drying in vacuum oven. The CR2032 coin-type half-cells were assembled in glove box ($H_2O$ < 0.1 ppm, $O_2$ < 0.1 ppm). The metal sodium was used as counter and reference electrode. The Glass Fiber (GF/A, Whatman) was employed as the separator. For the electrolyte, a solution of 1 M $NaClO_4$ in a mixture of ethylene carbonate (EC) and propylene carbonate (PC) at a volume ratio of 1:1, augmented with 5% fluoroethylene carbonate (FEC). The galvanostatic charge-discharge tests were conducted using Neware battery testing system at 30 ℃. Electrochemical impendence spectroscopy (EIS) was evaluated on a Gamry workstation with an amplitude of 5 mV and a frequency range from $10^5$ to $10^{-2}$ Hz.

## Material characterization

The crystal structure and morphology of the as-prepared samples were acquired by scanning electron microscope (SEM, JSM-7800F), transmission electron microscope (TEM, TALOS F200X), and The XRD analysis was conducted using Cu-Kα radiation with 2°/minute as the scan rate with a scan range from 10° to 80°($10 \leq 2\theta \leq 80$). The various metal ionic concentrations of samples were measured on an inductively coupled plasma mass spectrometry (ICP-OES, Avio 500). The hard X-ray absorption spectroscopy (XAS) was performed on the beamline BL14W1 and BL13SSW of the Shanghai Synchrotron Radiation Facility (SSRF), Shanghai, China. X-ray Photoelectron Spectroscopy (XPS) measurements were carried out using a Thermo Fisher Scientific ESCALAB QXi instrument, while Electron Energy Loss Spectroscopy (EELS) was performed on a ThermoFisher Scientific Spectra 300 microscope to ascertain the valence states of the elements throughout the cycling process. The customized Swagelok cell for in-situ XRD measurements during cycling was assembled with the Al foil as the current collector.

## Acknowledgments

During the preparation of this manuscript, the authors used ChatGPT (OpenAI) to improve language clarity and readability. The authors subsequently reviewed and edited the text and take full responsibility for the content of the manuscript.

**Funding:**

The authors gratefully acknowledge the financial support of

Shanghai Natural Science Foundation 25ZR1401430 (C.F.)

Science and Technology Cooperation Program of Shanghai Jiao Tong University in Inner Mongolia Autonomous Region-Action Plan of Shanghai Jiao Tong University for “Revitalizing Inner Mongolia through Science and Technology” 2023XYJG0001-01-01 (C.Y.).

We thank the Shanghai Synchrotron Radiation Facility of BL14W1 (https://cstr.cn/31124.02.SSRF.BL14W1) and BL13SSW (https://cstr.cn/31124.02.SSRF.BL13SSW) for the assistance on XAFS measurements.

**Author contributions:**
X.D. and B.R. contributed equally to this study.
Conceptualization: D.S., J.Z., C.Y., C.F.
Experiments: X.D., M.L., B.R.
AI model design and construction: X.D., Y.W.
Analysis: X.D., B.R., C.F.
Visualization: X.D., B.R.
Supervision: X.D., B.R., C.F.
Writing—original draft: X.D., B.R., C.F.
Writing—review & editing: X.D., B.R., C.F.

**Competing interests:** The authors declare that they have no known competing financial interests or personal relationships that could have appeared to influence the work reported in this paper.

**Data, code, and materials availability:** All relevant data supporting the findings of this study are available in this article and Supplementary Information. The data are available from the corresponding authors on reasonable request. Source data are provided with this paper.

## Supplementary Materials

This supplementary information file includes:
Notes S1–S2
Figures S1–S45
Tables S1–S16